\pdfoutput=1
\documentclass[twocolumn]{aastex702}

\usepackage{amsmath}
\usepackage{graphicx}
\graphicspath{{./}{figures/}}

\newcommand{\gaia}{{\itshape Gaia}}
\newcommand{\msun}{\ensuremath{M_\odot}}
\newcommand{\kms}{\ensuremath{\mathrm{km\,s^{-1}}}}
\newcommand{\masyr}{\ensuremath{\mathrm{mas\,yr^{-1}}}}

\newcommand{\dbic}{\ensuremath{\Delta\mathrm{BIC}}}

\shorttitle{Dormant Compact-Object Binary Candidates from \gaia\ DR4 and LAMOST DR13}
\shortauthors{Zhou \& Gu}

\begin{document}

\title{Dormant Compact-Object Binary Candidates from \gaia\ DR4, Proper-Motion Anomalies, and LAMOST DR13}

\author[orcid=0009-0006-1081-8203]{Junxing Zhou}
\affiliation{Department of Astronomy, Xiamen University, Xiamen, Fujian 361005, People's Republic of China}
\email{jxzhou@stu.xmu.edu.cn}

\author[orcid=0000-0003-3137-1851]{Wei-Min Gu}
\affiliation{Department of Astronomy, Xiamen University, Xiamen, Fujian 361005, People's Republic of China}
\email[show]{guwm@xmu.edu.cn}

% ============================================================================
% ABSTRACT (< 250 words)
% ============================================================================
\begin{abstract}
We combine \gaia\ DR4 non-single-star (NSS) solutions, multi-baseline proper-motion anomalies (PMa) from G23H and HGCA, and LAMOST DR13 spectroscopy to search for dormant compact-object binaries. Optical flux-ratio screening identifies 1,211 closed-orbit systems with $M_{2,\mathrm{cond}} \ge 1.1\,\msun$ below the single main-sequence minimum (288 Tier~1 systems with intervals including zero; 923 Tier~2 systems with positive intervals overlapping an equal-mass pair; Table~S1). For 607 high-priority closed orbits and long-period accelerations, we perform five-fold cross-validation on 66-month \gaia\ DR4 along-scan (AL) transits, independent MIST primary-mass estimation, joint AL and radial-velocity (RV) orbit inference, and LAMOST spectroscopic vetting, supplemented by GALEX ultraviolet, 2MASS/AllWISE infrared, SIMBAD, archival spectroscopic, and eRASS1 X-ray checks. This yields an Epoch-Verified Sample of 549 systems (310 closed orbits and 239 curvature-passing partial-orbit arcs; Table~S2). After contamination screening, Table~\ref{tab:priority} presents 17 closed-orbit Priority Candidates spanning the $3\,\msun$ black-hole boundary, the $2$--$3\,\msun$ mass gap, and neutron-star candidates on thick-disk or halo-like orbits. A semi-major axis consistency test ($\mathcal{R}_a = a_{\mathrm{ph}}/a_1$) confirms dark-companion consistency in 8 of 9 Tier~1 Priority Candidates, while the 8 massive Tier~2 systems show smaller $\mathcal{R}_a$ ($0.39$--$0.81$) requiring high-resolution spectroscopic follow-up. Continuous profile-likelihood and 25-yr HGCA analyses of the 239 partial-orbit arcs yield no robust lower mass bounds above $1.4\,\msun$ with current data, though their conservative lower bounds leave open wide massive companions detectable with \gaia\ DR5 and RV monitoring.
\end{abstract}


% ============================================================================
% SECTION 1: INTRODUCTION
% ============================================================================
\section{Introduction} \label{sec:intro}

Dormant (non-interacting) compact-object binaries consist of a luminous star orbiting a stellar-mass black hole (BH) or neutron star (NS) in a wide enough separation that mass transfer is absent or negligible. Because little or no accretion occurs, these systems remain faint in X-rays, and NS companions are generally missed by radio pulsar surveys unless they are actively beaming toward Earth. As a result, traditional X-ray binary and radio pulsar censuses sample only a small, strongly biased fraction of the Galactic compact-object binary population. Measuring the orbital reflex motion of the luminous companion via astrometry and radial velocities (RVs) directly detects these dormant systems without requiring accretion or radio beaming, providing clean dynamical probes of the compact-object mass distribution, the putative $2$--$5\,\msun$ mass gap, supernova natal kicks, and wide-binary survival.

Astrometric screening of the \gaia\ DR3 non-single-star (NSS) catalog combined with ground-based spectroscopic follow-up established \gaia~BH1, \gaia~BH2, and a growing sample of wide NS and massive white-dwarf binaries \citep{GaiaMission2016,GaiaDR3Overview2023,GaiaDR3NSS2023,Shahaf2019,Shahaf2023,Shahaf2024,Andrews2022,ElBadry2023BH1,ElBadry2023BH2,ElBadry2024NS1,ElBadry2024NS21}. The discovery of the $33\,\msun$, 11.6-yr halo binary \gaia~BH3 \citep{GaiaBH3_2024} demonstrated that astrometry can uncover massive dormant BHs at orbital periods exceeding a decade.

\gaia\ Data Release~4 (DR4) extends the astrometric baseline from 34 to 66 months and releases epoch-level along-scan (AL) astrometry, Radial Velocity Spectrometer (RVS) epoch velocities, and substantially expanded NSS catalogs \citep{GaiaDR4Overview2026,Arenou2026DR4Astrometric,DR4Documentation}. Accompanying DR4 studies have identified 26 high-confidence dormant BH binaries \citep{GaiaDR4Dormant2026} and confirmed that unresolved luminous inner binaries remain the dominant false-positive channel in photocenter-orbit searches \citep{GaiaDR4Multiple2026}. Even with a 66-month baseline, binaries with orbital periods $P \gtrsim 5$--$10\,\mathrm{yr}$ or sparse phase coverage can escape closed NSS orbit solutions, while systems with evolved luminous primaries or moderate companion flux ratios require joint photometric, spectroscopic, and kinematic diagnostics to separate compact companions from luminous multiples \citep{Jayasinghe2023,Wang2024G3425,ElBadry2026Followup}.

Proper-motion anomalies (PMa)—discrepancies between instantaneous and long-baseline proper motions across multi-year to $\sim 25\,\mathrm{yr}$ Hipparcos--\gaia\ baselines \citep{VanLeeuwen2007Hipparcos,Brandt2021HGCA,Kervella2022,G23H2026}—provide an essential physical complement to DR4 NSS catalogs. First, PMa achieves peak sensitivity across the $P \sim 1$--$30\,\mathrm{yr}$ orbital period regime where dormant BH and NS binaries reside, extending sensitivity well beyond the 66-month DR4 closed-orbit horizon. Second, PMa supplies a unified dynamical pre-filter spanning both closed DR4 orbits and unclosed long-period arcs, independent of single-release NSS pipeline completeness; cross-epoch proper-motion discrepancies also suppress single-release astrometric noise. Because PMa alone suffers from mass--period--eccentricity degeneracy, combining PMa catalogs with DR4 NSS solutions, 66-month epoch astrometry, and wide-field ground-based spectroscopy from LAMOST DR13 \citep{Cui2012LAMOST,Zhao2012LAMOST,Liu2020LAMOSTMRS,LAMOSTDR13v10} is required to resolve orbital parameters and rule out luminous stellar companions.

In this paper, we unite G23H, HGCA, \gaia\ DR4 NSS catalogs, and LAMOST DR13 spectroscopy into a Parent PMa--NSS Sample and carry out a multi-stage screening and epoch-level verification campaign. We release two complementary machine-readable catalogs: online Table~S1 (the Catalog Sample of 1,211 flux-ratio-screened closed orbits with $M_{2,\mathrm{cond}} \ge 1.1\,\msun$, carrying 3D kinematics and GALEX ultraviolet diagnostics) and online Table~S2 (the Epoch-Verified Sample of 549 systems—310 verified closed orbits and 239 curvature-passing partial-orbit arcs—carrying closed-orbit posterior summaries and conditional mass bounds for arcs, LAMOST FITS vetting, infrared SED checks, and eRASS1 X-ray limits). From the verified closed orbits, we isolate 17 Priority Candidates (Table~\ref{tab:priority}) spanning the $3\,\msun$ BH boundary, the mass gap, and NS candidates with thick-disk and halo-like Galactic kinematics. For the 239 partial-orbit arcs, continuous orbital optimization currently yields no robust lower mass bounds above $1.4\,\msun$; however, because these dual lower bounds minimize companion mass over all allowed orbital phases, inclinations, and eccentricities, the true companion masses can be substantially higher, making these curvature-detected arcs promising long-period targets for \gaia\ DR5 and multi-year RV monitoring.

% ============================================================================
% SECTION 2: DATA AND CANDIDATE SELECTION
% ============================================================================
\section{Data and Candidate Selection} \label{sec:selection}

\subsection{Input Catalogs and Cross-Release Matching} \label{sec:inputs}

For any astrometric binary, orbital reflex motion causes the instantaneous proper motion $\boldsymbol{\mu}_{\mathrm{inst}}$ measured over a short mission window to deviate from the long-baseline proper motion $\boldsymbol{\mu}_{\mathrm{long}}$ derived from position differences across widely separated epochs. The proper-motion anomaly vector is defined as
\begin{equation}
\Delta\boldsymbol{\mu} = \boldsymbol{\mu}_{\mathrm{inst}} - \boldsymbol{\mu}_{\mathrm{long}},
\qquad
\mathrm{S/N}_{\mathrm{PMa}} = \sqrt{\Delta\boldsymbol{\mu}^{\top}\mathbf{\Sigma}_{\Delta\mu}^{-1}\Delta\boldsymbol{\mu}},
\end{equation}
where $\mathbf{\Sigma}_{\Delta\mu}$ is the $2\times 2$ covariance matrix of $\Delta\boldsymbol{\mu}$, corresponding to a tangential velocity anomaly $\Delta v_\perp \approx 4.74\,(d/\mathrm{kpc})\,(\Delta\mu/\masyr)\,\kms$. The two PMa catalogs used here are strongly complementary: HGCA \citep{Brandt2021HGCA} leverages the $\sim 25\,\mathrm{yr}$ Hipparcos--\gaia\ baseline for bright stars ($G \lesssim 12$) to maximize sensitivity to decade-scale orbits, whereas G23H \citep{G23H2026} extends multi-baseline DR2--DR3 and Hipparcos--DR3 PMa tests to millions of fainter stars ($G < 16$).

Our search combines three all-sky astrometric and spectroscopic archives:
\begin{enumerate}
\item \textit{Multi-baseline PMa catalogs:} From the 18,061,961-source G23H catalog, we removed ambiguous cross-release matches, masked DR2-dependent PMa tests in regions with coherent systematic proper-motion offsets, and restricted the search to $\varpi\ge 1\,\mathrm{mas}$ and $G<16$. The cleaned pool contains 2,760,806 sources, of which 2,681,302 trigger at least one DR2--DR3 or Hipparcos--DR3 PMa test at a nominal 0.1\% false-positive rate, while the remaining 79,504 enter through complementary orbit or spectroscopic criteria. Joining this pool with the complete Hipparcos--\gaia\ Catalog of Accelerations (HGCA EDR3, 115,346 sources) yields a Parent PMa union of 2,839,221 unique sources (36,931 in common).
\item \textit{\gaia\ DR4 NSS and auxiliary tables:} We use \texttt{nss\_two\_body\_orbit} (5,901,111 rows, 5,668,798 sources) and its bright-star supplement \texttt{nss\_two\_body\_orbit\_supp} (37,603 rows, 37,087 sources) for closed orbits, together with the DR4 acceleration tables for orbital arcs. Unique reciprocal matches in \texttt{dr3\_neighbourhood} guard against cross-release misidentifications. Initial catalog primary-mass estimates are drawn from \texttt{nss\_masses} and \texttt{nss\_masses\_supp}, while \texttt{nss\_resolved\_pair}, \texttt{nss\_resolved\_pair\_supp}, and \texttt{nss\_vim\_fl} flag resolved binaries and variability-induced motion that can mimic compact-object orbits \citep{GaiaDR4Overview2026,Arenou2026DR4Astrometric,DR4Documentation}.
\item \textit{LAMOST DR13 v1.0 spectroscopy:} We cross-match the full medium-resolution (MRS, $R\approx7500$) and low-resolution (LRS, $R\approx1800$) catalogs—comprising the MRS general and stellar-parameter tables (3,958,829 parameter rows) and the LRS general, AFGK, and M-star catalogs \citep{Cui2012LAMOST,Zhao2012LAMOST,Liu2020LAMOSTMRS,LAMOSTDR13v10}. At the initial catalog-matching stage, LAMOST DR13 supplies catalog stellar parameters ($T_{\mathrm{eff}}$, $\log g$, $[\mathrm{Fe/H}]$) and RV coverage flags. During epoch-level verification (Section~\ref{sec:epoch_method}), we use the MRS and LRS spectra for synthetic-template cross-correlation, nightly MRS RV extraction, and H$\alpha$ equivalent-width measurements.
\end{enumerate}

Comparing the 2,839,221-source PMa union against the union of all 12 DR4 NSS tables shows that 916,959 sources have DR4 closed-orbit solutions, 315,030 have DR4 acceleration solutions, and 1,060,415 have a reliable DR4 match without any published NSS solution (\texttt{PMA\_ONLY\_NO\_NSS}). Under a strict reliable-match cut requiring no published DR4 NSS solution and no LAMOST DR13 epochs, G23H and HGCA contribute 806,078 and 8,286 newly covered astrometric targets, respectively, demonstrating the complementary reach of multi-baseline PMa beyond closed DR4 NSS tables.

\subsection{Zero-Threshold Funnel and Tiered Classification} \label{sec:funnel}

Rather than imposing premature hard cuts on period, mass, or PMa significance before inspecting the DR4 orbital distribution, we rank the complete union of 1,238,749 closed-orbit systems across three discovery channels: PMa-only (719,386 sources), non-PMa with LAMOST DR13 spectroscopy (321,790 sources), and PMa with LAMOST DR13 spectroscopy (197,573 sources; Table~\ref{tab:funnel}). In parallel, we assemble 30,793 long-period unclosed orbital arcs (Tier~3) combining HGCA accelerations (19,788 sources, of which 837 have LAMOST DR13 RVs) and G23H acceleration-only systems (11,005 sources).

Closed orbits are ranked by dynamical evidence prior to retrieving full source diagnostics. Targeted \gaia\ Archive TAP queries retrieve complete photometry, astrometry, and \texttt{nss\_masses} records for the dynamically highest-ranked sources across all channels, high-ranked PMa sources and arcs, literature controls, and all joint solutions satisfying $M_{2,\mathrm{cond}}\ge 0.5\,\msun$ or conditional mass function $f_{\mathrm{cond}}\ge 0.05\,\msun$ (104,789 sources in total, 100\% returned). Applying our optical flux-ratio screen and $M_{2,\mathrm{cond}}\ge 1.1\,\msun$ defines the 1,211-source Catalog Sample (Table~S1).

To test whether the unseen companion can be a luminous main-sequence (MS) star or an equal-mass MS inner binary, we compare the DR4 optical flux-ratio upper bound $(F_2/F_1)_{\max}$ against MIST v1.2 luminosity lower bounds for both configurations \citep{Choi2016MIST,Dotter2016MIST}. We extend the isochrone grid to $\log(\mathrm{age}/\mathrm{yr})=6.0$ and use signed flux-ratio intervals for joint \texttt{AstroSpectroSB1} solutions. DR4 \texttt{nss\_masses} estimates carrying only the \texttt{M} primary-mass flag remain eligible \citep{DR4Documentation,GaiaDR4Apsis2026}; this flag frequently accompanies evolved giants, inner-orbit lower limits, fractional parallax errors above 20\%, or FLAME warnings, which is why we independently recompute the primary-mass interval $M_1$ during epoch verification using MIST isochrones, 3D dust maps, parallax, and LAMOST or \gaia\ atmospheric parameters. We classify candidates into three physical tiers:
\begin{itemize}
\item \textbf{Tier~1 (288 Catalog Sample sources):} The DR4 catalog optical flux-ratio upper bound $(F_2/F_1)_{\max}$ falls below the minimum predicted for a single main-sequence companion, and its signed interval $[(F_2/F_1)_{\min}, (F_2/F_1)_{\max}]$ spans zero---consistent with a completely dark companion ($F_2/F_1 = 0$). Only 25 of these 288 systems, including G1523 in Table~\ref{tab:priority}, also fall below the minimum for an equal-mass main-sequence pair.
\item \textbf{Tier~2 (923 Catalog Sample sources):} The same single-star upper-bound test is satisfied, but the catalog flux-ratio interval is strictly positive ($(F_2/F_1)_{\min} > 0$, indicating a non-zero inferred optical light contribution) and overlaps the predicted range for an equal-mass main-sequence pair.
\item \textbf{Tier~3 (30,793 parent arcs):} HGCA or G23H acceleration targets without a published DR4 closed orbit.
\end{itemize}

\subsection{Pipeline Validation} \label{sec:controls}

We evaluated our blind selection pipeline against 28 published compact-object binary benchmarks (comprising 4 \gaia\ DR3 BH/NS benchmarks, 21 wide NS binaries from \citealt{ElBadry2024NS21}, and 3 literature compact-object candidates including G3425). Twenty-two fall within our closed-orbit ranking coverage, while six lie outside (including southern-sky systems such as \gaia~BH2 absent from G23H, HGCA, and LAMOST). Without manual tuning, the pipeline recovers \gaia~BH3 (\gaia\ DR4 4318465066420528000) at Tier~1 Rank~\#1 ($M_2 = 32.68^{+0.85}_{-0.82}\,\msun$), the newly published DR4 dormant BH \gaia\ DR4 6905816175086865792 (\gaia~BH26; \citealt{GaiaDR4Dormant2026}) at Tier~1 Rank~\#2 ($M_2 = 8.22^{+0.91}_{-0.84}\,\msun$), J1150$-$2203 in Tier~1, and the mass-gap candidate G3425 \citep{Wang2024G3425} in Tier~2 (where its DR4 flux-ratio interval falls below the single-MS luminosity lower bound while remaining compatible with an equal-mass inner binary). For the bright, nearby ($d=0.30\,\mathrm{kpc}$) benchmark \gaia~BH26, the strict out-of-sample Gaussian log-likelihood cross-validation cut rejects $H_2$ because the acceleration model absorbs the strong orbital residuals into a large additive jitter ($5.63\,\mathrm{mas}$ vs.\ $0.39\,\mathrm{mas}$ for $H_2$), whereas $\dbic=+235.8$ overwhelmingly favors the closed Keplerian orbit.

\begin{deluxetable*}{p{0.28\textwidth}rp{0.53\textwidth}}
\tabletypesize{\footnotesize}
\tablewidth{\textwidth}
\tablecaption{Candidate Selection and Epoch Verification Funnel \label{tab:funnel}}
\tablehead{\colhead{Selection Stage} & \colhead{Sources} & \colhead{Selection Criterion and Sample Composition}}
\startdata
Parent PMa union & 2,839,221 & G23H cleaned pool (2,760,806) $\cup$ HGCA EDR3 (115,346); 36,931 overlap (916,959 closed NSS, 315,030 acceleration, 1,060,415 PMa-only) \\
Ranked closed orbits & 1,238,749 & All DR4 closed orbits in PMa-only (719,386), non-PMa+LAMOST (321,790), and PMa+LAMOST (197,573) channels \\
TAP diagnostic subset & 104,789 & Top dynamically ranked orbits/arcs, literature controls, and all joint solutions with $M_{2,\mathrm{cond}}\ge 0.5\,\msun$ or $f_{\mathrm{cond}}\ge 0.05\,\msun$ \\
Catalog Sample (Table~S1) & 1,211 & $M_{2,\mathrm{cond}}\ge1.1\,\msun$ and flux-ratio upper bound below the single-MS minimum. Tier~1 (288) includes zero. Tier~2 (923) is positive and overlaps the equal-mass MS pair range. \\
Parent orbital arcs (Tier~3) & 30,793 & Unclosed HGCA (19,788) and G23H acceleration-only (11,005) targets without DR4 closed orbits \\
Epoch-verification input pool & 607 & Tier~1 ($M_{2,\mathrm{cond}}\ge 1.4\,\msun$, or $1.1$--$1.4\,\msun$ with LAMOST: 172), Tier~2 ($\ge 2.0\,\msun$: 148), Tier~3 ($\ge 3$ LAMOST nights + high PMa/accel.\ sig.: 287) \\
Epoch-Verified Sample (Table~S2) & 549 & 310 closed orbits passing 5-fold AL cross-validation and RV consistency (8 failed CV, 2 RV conflicts) + 239 Tier~3 arcs with $\Delta\chi^2_{\mathrm{scaled}}\ge 53$ (48 below) \\
Priority Candidates (Table~\ref{tab:priority}) & 17 & Closed orbits passing mass/kinematic thresholds plus infrared, GALEX NUV, SIMBAD, and LAMOST contamination screening (Tier~1: 9; Tier~2: 8) \\
\enddata
\end{deluxetable*}

% ============================================================================
% SECTION 3: EPOCH-LEVEL VERIFICATION AND CONTAMINATION SCREENING
% ============================================================================
\section{Epoch-Level Verification and Multi-Wavelength Screening} \label{sec:epoch}

\subsection{Epoch-Level Verification Protocol} \label{sec:epoch_method}

To test the orbital reliability and dark-companion nature of our highest-priority candidates directly against epoch data, we select 607 targets for detailed verification: (1) all Tier~1 sources with $M_{2,\mathrm{cond}}\ge 1.4\,\msun$ plus all Tier~1 sources with $1.1\le M_{2,\mathrm{cond}}/\msun<1.4$ that have LAMOST DR13 spectroscopy (172 targets); (2) all Tier~2 systems with $M_{2,\mathrm{cond}}\ge 2.0\,\msun$ (148 targets); and (3) all Tier~3 orbital arcs with at least three LAMOST nights and either a calibrated HGCA PMa $p\le 10^{-6}$ or a G23H PMa with DR4 acceleration significance $\ge 200$ (287 targets). Every massive closed-orbit candidate in Table~S1 ($M_{2,\mathrm{cond}}\ge 1.4\,\msun$ in Tier~1 and $\ge 2.0\,\msun$ in Tier~2) enters this pool.

We use the available 66-month \gaia\ DR4 AL transits, RVS velocities, and matched LAMOST DR13 MRS and LRS spectra. The tests depend on orbit class and data coverage.
\begin{enumerate}
\item \textit{Five-fold AL cross-validation.} For closed orbits we randomly divide transits into five groups, keeping each transit intact. We compare a Keplerian photocenter orbit ($H_2$) with single-star ($H_0$) and seven- and nine-parameter acceleration models ($H_1$), each with fitted jitter. In each fold we fit four groups and predict the fifth. Minimum gains in summed predictive log likelihood, reductions in held-out fixed-variance $\chi^2$, and reductions in full-data BIC are $(10,20,10)$ against $H_0$ and $(5,10,10)$ against each $H_1$ model. Table~S2 reports all three comparisons.
\item \textit{Independent primary-mass interval:} To avoid relying solely on DR4 catalog primary masses—especially for evolved giants carrying the DR4 \texttt{M} flag—we apply the official \gaia\ DR4 per-source parallax bias correction (\texttt{tentative\_parallax\_bias}, adding a $7\,\mu\mathrm{as}$ systematic floor in quadrature following \citealt{GaiaDR4Dormant2026}; median correction $+58.0\,\mu\mathrm{as}$ across our verified closed orbits and $+58.2\,\mu\mathrm{as}$ across the Tier~3 arcs) before computing distances and extinction-corrected $M_G$. We then fit LAMOST DR13 spectroscopic parameters ($T_{\mathrm{eff}}$, $\log g$, $[\mathrm{Fe/H}]$; falling back to \gaia\ DR4 astrophysical parameters when LAMOST is unavailable) and $M_G$ using 3D dust maps \citep{Edenhofer2024Dust} onto MIST v1.2 isochrones ($[\mathrm{Fe/H}]\in[-2.5,+0.5]$), adopting the $\Delta\chi^2\le 4$ mass interval. We draw $M_1$ uniformly over this interval, independently of the orbital samples. The credible intervals for $M_2$ are conditional on this choice. For the 17 Priority Candidates we also recomputed $M_2$ from the same orbital samples using a triangular distribution peaked at the best-fitting $M_1$, a profile likelihood, and the best-fitting $M_1$ alone. Within the accepted interval we weighted the best fit in each populated $0.01\,\msun$ bin by $\exp(-\Delta\chi^2/2)$ for the profile calculation. Fourteen systems met the mass criteria under all four assumptions.
\item \textit{Joint AL+RV MCMC orbit inference:} Using \texttt{emcee} \citep{ForemanMackey2013emcee}, we sample the shared astrometric and spectroscopic orbital parameters (enforcing positive RV semi-amplitude $K>0$ to eliminate the $(\Omega,\omega,K)\to(\Omega+\pi,\omega+\pi,-K)$ orientation degeneracy and allowing eccentricities up to $e=0.995$) jointly with independent RV zero-point offsets for \gaia\ RVS and multi-night LAMOST MRS-B/R datasets. Combining the photocenter semi-major axis, RV semi-amplitude, and independent $M_1$ interval yields posterior distributions for $M_2$ and the in-phase luminosity fraction $\beta = [M_2/(M_1+M_2)][1 - a_{\mathrm{ph}}/(\varpi a_1)]$ (where $\beta\le 0$ acts as a dark-companion boundary diagnostic), while recording whether the chains satisfy the $50\tau$ autocorrelation-length convergence diagnostic.
\item \textit{LAMOST FITS spectroscopic vetting:} Using the downloaded FITS spectra directly, we cross-correlate MRS exposures against BOSZ synthetic templates \citep{Bosz2024} to search for replicated SB2 peaks indicative of a luminous companion, extract nightly MRS velocities for multi-night targets, and measure vacuum H$\alpha$ equivalent widths across both MRS and LRS spectra. Strong H$\alpha$ emission is a classic signature of circumstellar disks in Be stars, Herbig Ae/Be stars, or young stellar objects (YSOs), as well as chromospherically active or interacting binaries, any of which can distort primary-mass or flux-ratio inferences.
\end{enumerate}

All 320 closed-orbit targets (172 Tier~1 and 148 Tier~2) completed joint analyses, of which 312 pass five-fold AL cross-validation (8 fail, including the high-SNR benchmark \gaia~BH26; Section~\ref{sec:controls}). Two cross-validation-passing systems are excluded due to severe RV-amplitude conflicts between DR4 and LAMOST MRS: \gaia\ DR4 1375023957225438976 (DR4 $e=0.990$, $M_{2,\mathrm{cond}}=3.65\,\msun$ vs.\ epoch AL+RV $M_2=0.21\,\msun$) and \gaia\ DR4 505747727855613056 (single-night 2023 September 29 MRS velocity offset of $\sim 54\,\kms$ from the \gaia\ orbit, $\chi^2=3442$). This leaves 310 verified closed orbits (166 Tier~1 and 144 Tier~2), of which 308 (99.4\%, including all 17 Priority Candidates in Table~\ref{tab:priority}) satisfy the $50\tau$ chain-length diagnostic. Applying the official DR4 parallax bias correction resolves 36 of 39 systems whose uncorrected $\beta$ 95\% intervals lay below zero (including \gaia~BH3 and four distant Table~\ref{tab:priority} giants \gaia\ DR4 1321277732916245376 [G1321], \gaia\ DR4 4574036236330142464 [G4574], \gaia\ DR4 1949670755867602816 [G1949], and \gaia\ DR4 1523130200711804800 [G1523]); the remaining two non-Table~\ref{tab:priority} systems with localized RVS or MRS epoch tensions are retained in Table~S2 with diagnostic flags. Among the 287 Tier~3 arcs, all 287 completed epoch astrometry fits and 239 pass the error-scaled astrometric curvature threshold ($\Delta\chi^2_{\mathrm{scaled}}\ge 53$; 48 fall below). Online Table~S2 retains these 549 verified systems (310 verified closed orbits and 239 curvature-passing Tier~3 arcs), together with MRS/LRS FITS counts, SB2 and H$\alpha$ vetting results, independent $M_1$ intervals, and multi-wavelength flags. Within this 549-source Epoch-Verified Sample, LAMOST atmospheric parameters enter 399 independent MIST primary-mass fits, H$\alpha$ equivalent widths are measured for 424 targets, and nightly MRS velocities enter 40 closed-orbit joint fits. As a separate test, we used five contiguous time blocks for the six Priority Candidates whose median periods exceed their AL spans. G2060, G1949, G1321, and G1523 passed. G5423 and G3823 lost predictive log likelihood relative to $H_0$. For both systems, the loss of predictive likelihood is concentrated in the final held-out time block, indicating sensitivity to extrapolation beyond the earlier astrometric observations. We retain both under the original selection.

\subsection{Multi-Wavelength Contamination Screening} \label{sec:contamination}

Before selecting our Priority Candidates (Table~\ref{tab:priority}), we apply a uniform multi-wavelength screen across the verified pool to eliminate luminous-star, disk, and YSO false positives:
\begin{itemize}
\item \textit{Infrared SED screening:} We cross-match \gaia\ $G/BP/RP$, 2MASS $J/H/K_s$, and AllWISE W1--W4 photometry \citep{AllWiseIRSA}, fit MIST v1.2 photospheres in the optical and near-infrared using our atmospheric parameters, extinction, and parallax prior, and test usable WISE magnitudes and $\mathrm{W1}-\mathrm{W2}$/$\mathrm{W2}-\mathrm{W3}$ colors against the photospheric prediction (adopting $0.05\,\mathrm{mag}$ optical/NIR and $0.10\,\mathrm{mag}$ WISE error floors, flagging excess at $\ge 0.3\,\mathrm{mag}$ and $\ge 3\sigma$). Bright stars whose AllWISE W1 or W2 measurements carry only the lowercase \texttt{h} bright-star halo flag remain eligible if those halo-flagged bands are masked and the remaining tested WISE bands show no excess. Among the initial 607 targets, this screen identifies 20 infrared-excess systems and 3 known young-star/Herbig systems—for example, \gaia\ DR4 3123854268434443648 (G3123), the spectroscopically confirmed Herbig star VOS~1635 \citep{Vioque2022Herbig}, and \gaia\ DR4 4305603185519234816 (G4305), a SIMBAD emission-line star with a $0.35\,\mathrm{mag}$ W3 excess. Table~S2 retains 19 infrared-excess systems and one young star. An empty excess flag (186 targets) indicates no determination. WISE constraints remain incomplete for G1310, G5423, G9439, G2003, and G1998.
\item \textit{Spectroscopic, SIMBAD, and ultraviolet cuts:} We exclude any target with a SIMBAD composite spectral type, eclipsing-binary (\texttt{EB*}), or emission-line (\texttt{Em*}) classification \citep{Wenger2000SIMBAD}, detected LAMOST H$\alpha$ emission, replicated MRS SB2 peaks, or measured GALEX ultraviolet excess $R_{\mathrm{NUV}}>5$ (defined in Section~\ref{sec:pop_kin_nuv}). Targets lacking GALEX sky coverage are retained rather than excluded.
\end{itemize}

% ============================================================================
% SECTION 4: POPULATION PROPERTIES AND PRIORITY CANDIDATES
% ============================================================================
\section{Population Properties and Priority Candidates} \label{sec:results}

\subsection{Orbital, Kinematic, and Ultraviolet Properties} \label{sec:pop_kin_nuv}

\begin{figure*}[htbp]
\centering
\includegraphics[width=0.98\textwidth]{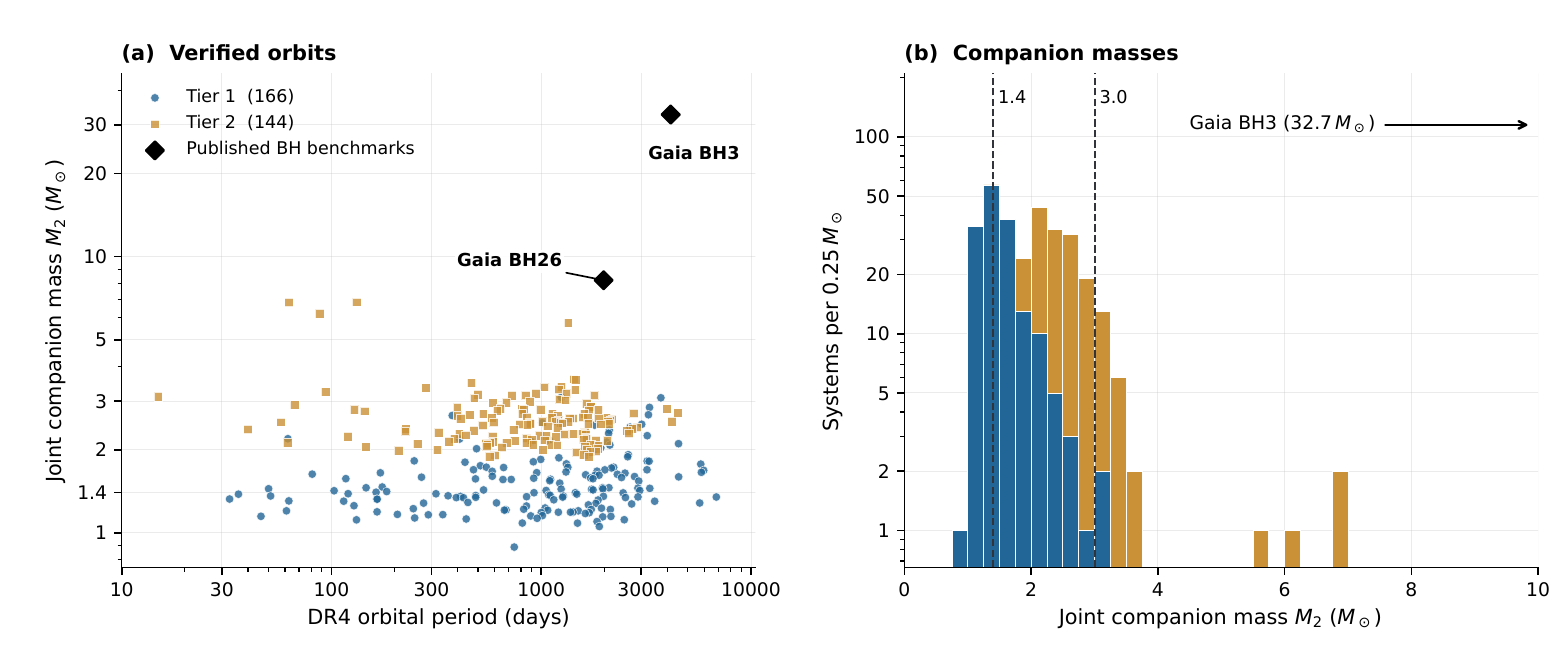}
\caption{Orbital period and companion mass for the 310 verified closed orbits in the Epoch-Verified Sample (Table~S2). (a) Joint AL+RV posterior median $M_2$ versus DR4 catalog period. Circles and squares show Tier~1 and Tier~2 systems, respectively, and black diamonds mark the published benchmarks \gaia~BH3 and \gaia~BH26 (shown for reference; see Section~\ref{sec:controls}). (b) Logarithmic companion-mass histogram with vertical dashed boundaries at $1.4\,\msun$ and $3.0\,\msun$; the arrow at the right edge indicates \gaia~BH3 ($32.7\,\msun$). \label{fig:orbits}}
\end{figure*}

The 1,211-source Catalog Sample (Table~S1) spans the full sky, with 673 systems at low Galactic latitude ($|b|<20^\circ$) and a median parallax-bias-corrected distance of $0.52\,\mathrm{kpc}$; its primaries include 420 giants and subgiants with $\log g<3.5$. Figure~\ref{fig:orbits} shows the joint companion-mass and orbital-period distribution for the 310 verified closed-orbit systems in Table~S2 (together with the published benchmark \gaia~BH26). The central 80\% of the verified closed orbits span DR4 catalog periods of $165$--$2622\,\mathrm{d}$ and eccentricities of $0.07$--$0.57$. Both tiers have catalog flux-ratio upper bounds below the single-MS minimum. Tier~1 intervals include zero, whereas Tier~2 intervals are positive and overlap the equal-mass MS pair range.

\begin{figure*}[htbp]
\centering
\includegraphics[width=0.98\textwidth]{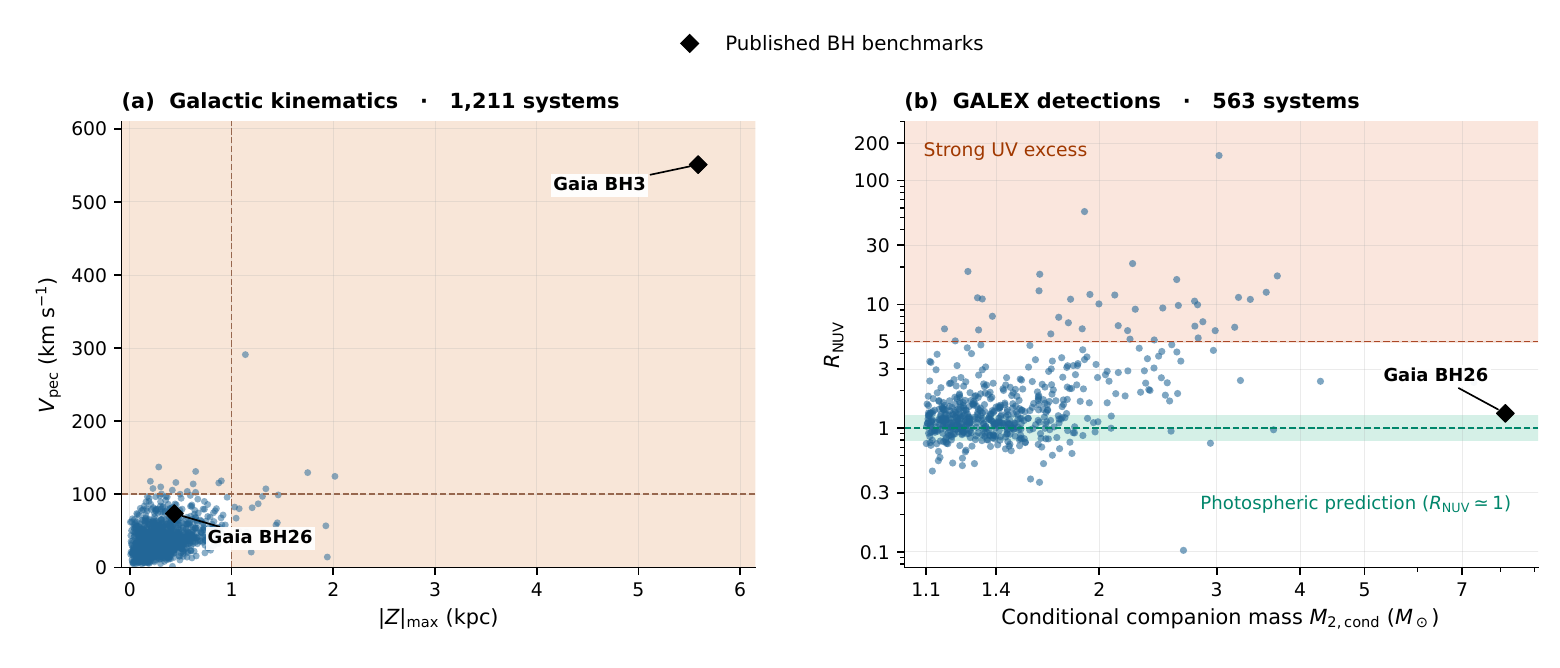}
\caption{Galactic kinematics and UV photometry. (a) Shading marks $V_{\rm pec}\ge100\,\kms$ or $|Z|_{\max}\ge1$ kpc for the 1,211 catalog systems. (b) The 563 GALEX measurements relative to the photospheric prediction. Shading indicates ratios of 0.8--1.25 and strong excesses above 5. Black diamonds mark \gaia~BH26 and, in (a) only, \gaia~BH3. \label{fig:kin_nuv}}
\end{figure*}

Natal kicks imparted during core-collapse supernovae can propel NS and BH binaries onto thick-disk and halo-like Galactic orbits with elevated peculiar velocities $V_{\mathrm{pec}}$ and large vertical excursions $|Z|_{\max}$ above the Galactic midplane \citep[e.g.,][]{ElBadry2024NS21}. We compute 3D space velocities and Galactic orbits for all 1,211 Catalog Sample sources using Astropy \citep{Astropy2013,Astropy2018,Astropy2022}, adopting the \citet{Schonrich2010} solar peculiar motion $(U_\odot, V_\odot, W_\odot) = (11.1, 12.24, 7.25)\,\kms$, Galactocentric distance $R_\odot = 8.277\,\mathrm{kpc}$ \citep{GRAVITY2022}, local circular speed $V_{\mathrm{circ}} = 236\,\kms$, and 3D orbit integration with galpy over 2 Gyr at 1 Myr output intervals in the \texttt{MWPotential2014} Galactic potential \citep{Bovy2015}, after applying the official \gaia\ DR4 per-source parallax bias correction (\texttt{tentative\_parallax\_bias}; \citealt{DR4Documentation,GaiaDR4Dormant2026}). Figure~\ref{fig:kin_nuv}(a) shows $V_{\mathrm{pec}}$ versus $|Z|_{\max}$: 19 systems exceed $V_{\mathrm{pec}} = 100\,\kms$ and 21 exceed $|Z|_{\max} = 1.0\,\mathrm{kpc}$, including our Tier~1 NS Priority Candidates \gaia\ DR4 3823230082735545856 (G3823; $V_{\mathrm{pec}} = 116.1\,\kms$), G4574 ($|Z|_{\max} = 1.30\,\mathrm{kpc}$), G1523 ($|Z|_{\max} = 1.94\,\mathrm{kpc}$), G1310 ($|Z|_{\max}=1.08$ kpc), and G1321 ($|Z|_{\max} = 1.93\,\mathrm{kpc}$). For each of these five systems, all 512 independent Gaussian perturbations of parallax, proper motions, and systemic RV using their marginal errors retained at least one kinematic criterion. This sensitivity test holds the potential fixed and neglects error correlations.

Near-ultraviolet (NUV) photometry provides a sensitive test against hot luminous companions (e.g., A-, F-, or B-type main-sequence stars, hot young white dwarfs, or chromospherically active binaries) hidden next to cooler giant or subgiant primaries \citep{Bianchi2017AIS,Yamaguchi2024WD,AnGu2026}. Cross-matching the 1,211-source Catalog Sample with GALEX AIS within $3''$ yields NUV flux-ratio measurements for 563 systems (46.5\%). The other 648 systems, including nine Priority Candidates, lack usable ratios. Following \citet{AnGu2026}, we predict the extinguished single-star NUV magnitude using MIST v1.2 nonrotating GALEX and \gaia\ synthetic photometry \citep{Choi2016MIST} with 16-nearest-neighbor Gaussian weights in $(\log T_{\mathrm{eff}},\log g,[\mathrm{M/H}],M_{G,0})$ at scales $(0.025,0.30,0.30,0.35)$ and differential extinction $A_{\mathrm{NUV}}/A_V=2.65$, $A_G/A_V=0.789$ \citep{Cardelli1989UV}, defining $R_{\mathrm{NUV}}=10^{0.4(m_{\mathrm{NUV,mod}}-m_{\mathrm{NUV,obs}})}$ (recorded with photometric error $\sigma_R=(\ln 10/2.5)R_{\mathrm{NUV}}\sigma_{\mathrm{NUV}}$ in Table~S1). Figure~\ref{fig:kin_nuv}(b) shows 39 systems above $R_{\rm NUV}=5$, excluded from the priority list. The eight measured Priority Candidates span 0.75 to 3.64. A ratio near unity indicates agreement with the primary photosphere.

\subsection{Priority Closed-Orbit Candidates, Semi-Major Axis Consistency, and LAMOST Spectra} \label{sec:epoch_closed}

Table~\ref{tab:priority} lists the 17 Priority Candidates that pass both our dynamical selection criteria and the multi-wavelength contamination screen (Section~\ref{sec:contamination}). Specifically, we exclude published benchmarks and require: for Tier~1, either $M_2 \ge 2.5\,\msun$ or $1.4 \le M_2/\msun \le 2.0$ combined with thick-disk/halo kinematics ($V_{\mathrm{pec}}\ge 100\,\kms$ or $|Z|_{\max}\ge 1.0\,\mathrm{kpc}$); and for Tier~2, $M_2 \ge 3.0\,\msun$. All 17 Priority Candidates have \texttt{AstroSpectroSB1} solutions and satisfy $50\tau$ MCMC convergence. We additionally vetted all 17 systems against \gaia\ DR4 internal RVS diagnostics, SIMBAD, APOGEE DR17 \citep{Abdurrouf2022}, GALAH, RAVE, \gaia-ESO, SB9 \citep{Pourbaix2004SB9}, WDS \citep{Mason2001WDS}, and TESS/ZTF/ASAS-SN variability catalogs, finding in the available data no confirmed SB2, eclipsing binary, or resolved luminous inner companion.

\begin{figure*}[p]
\centering
\includegraphics[width=0.96\textwidth]{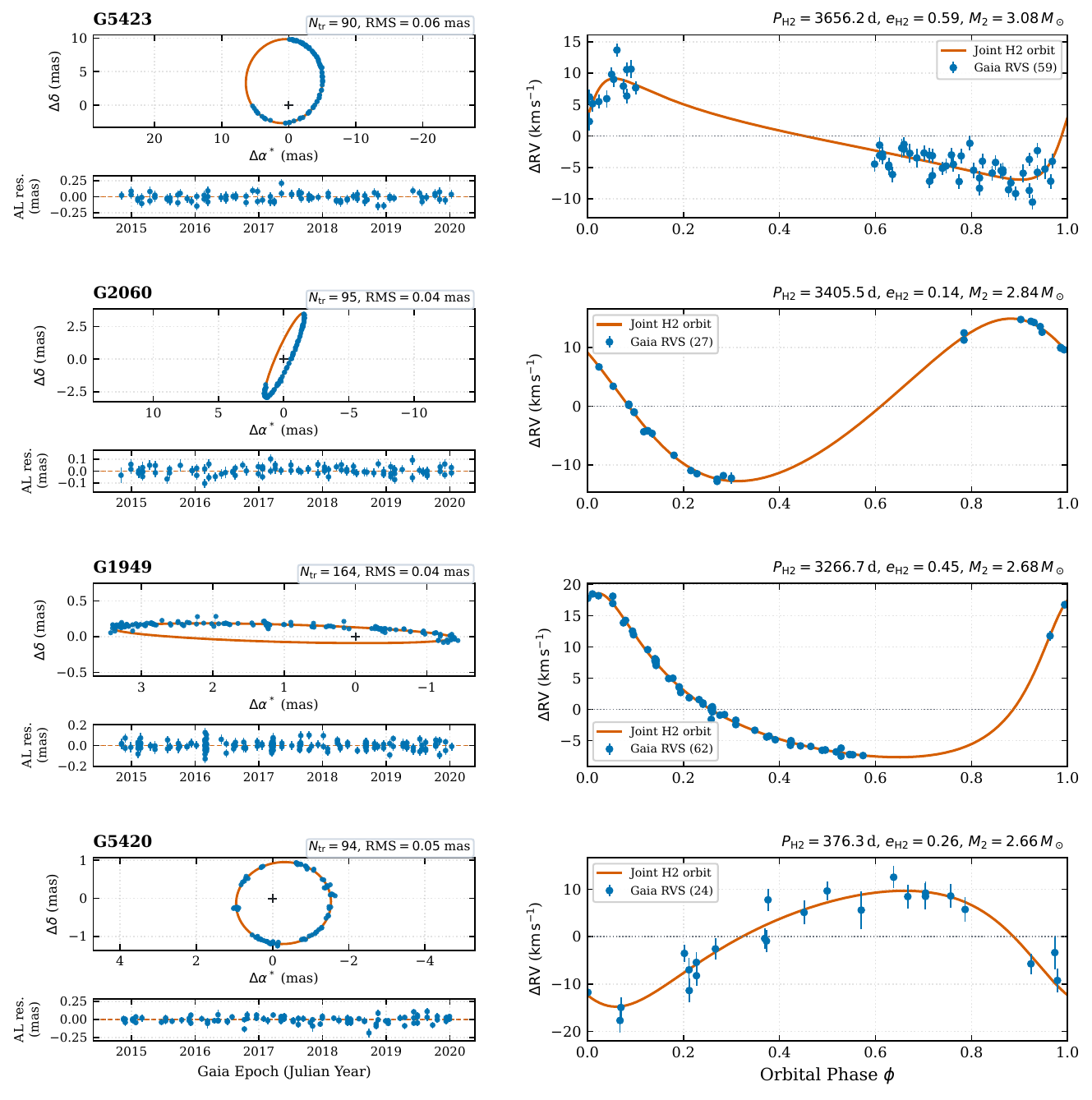}
\caption{Joint epoch analyses of our four highest-mass Tier~1 Priority Candidates from Table~\ref{tab:priority}: G5423, G2060, G1949, and G5420. Left panels show the reconstructed 2D DR4 photocenter orbits (red), 66-month AL transit projections (blue), and 1D AL residuals with $\pm 1\sigma$ uncertainties in the strip beneath each orbit. Right panels show phase-folded \gaia\ DR4 RVS velocities overlaid with the joint $H_2$ RV curve; for the narrow-lined cool giants G2060 and G1949, individual RVS uncertainties ($\sim 0.4\,\kms$) are smaller than the plotted symbols. Labels report the $H_2$ period and eccentricity and the joint posterior median $M_2$ from Table~\ref{tab:priority}. \label{fig:priority_orbits}}
\end{figure*}

\begin{figure*}[t]
\centering
\includegraphics[width=0.98\textwidth]{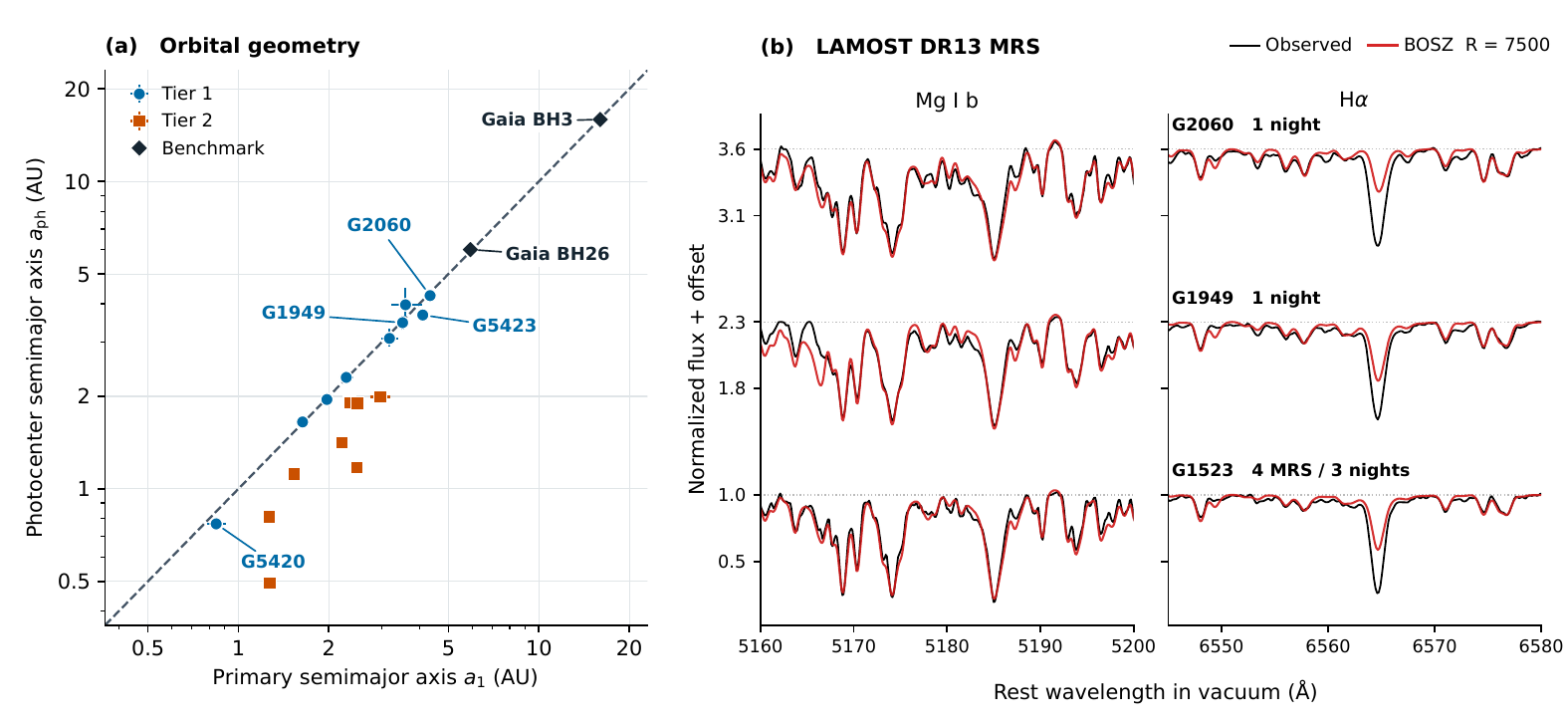}
\caption{Photocenter motion and spectra. (a) Photocenter versus primary semimajor axis for the 17 Priority Candidates and two benchmarks, with conditional parallax covariance restored. Bars span the 16th to 84th percentiles. The dashed line marks $\mathcal R_a=1$. (b) LAMOST MRS spectra (black) and velocity-aligned BOSZ models (red, $R=7500$) for G2060 and G1949 (one night each) and G1523 (highest signal-to-noise spectrum of four across three nights). We selected grid models near the stellar parameters, with $(T_{\rm eff},\log g)=(4250,2.0),(4750,2.5),(4750,3.0)$, respectively. The observed H$\alpha$ cores are deeper than the models. No obvious secondary lines or H$\alpha$ emission appear in these spectra. \label{fig:axis_lamost}}
\end{figure*}

Figure~\ref{fig:priority_orbits} presents the epoch-level astrometric and RV verification for our four highest-mass Tier~1 Priority Candidates: \gaia\ DR4 5423318808838345088 (G5423; $M_2 = 3.08^{+0.23}_{-0.21}\,\msun$, $P = 3656\,\mathrm{d}$, $e = 0.59$) near the $3\,\msun$ BH boundary, and \gaia\ DR4 2060937621765951616 (G2060; $2.84^{+0.49}_{-0.56}\,\msun$), G1949 ($2.68^{+0.28}_{-0.31}\,\msun$), and \gaia\ DR4 542086827660807680 (G5420; $2.66^{+0.30}_{-0.28}\,\msun$) within the $2.6$--$2.9\,\msun$ mass gap, all with tight DR4 catalog optical flux-ratio bounds ($(F_2/F_1)_{\max} = 0.020$--$0.084$). Both G2060 (1 MRS night) and G1949 (1 MRS + 1 LRS night) show no H$\alpha$ emission or obvious double-lined features in their LAMOST MRS spectra (Figure~\ref{fig:axis_lamost}(b)), with parallax-calibrated luminosity fractions consistent with zero; because each currently has only a single MRS night, multi-epoch high-resolution spectroscopy is still needed for confirmation. Because G5420 has an orbital period close to one year ($376.3\,\mathrm{d}$), an RV-only Keplerian search on its 24 \gaia\ RVS epochs independently recovers a compatible period and phase ($P = 373.4 \pm 2.9\,\mathrm{d}$, $K = 12.3 \pm 0.9\,\kms$; forcing $365.25\,\mathrm{d}$ increases RV $\chi^2$ from 25.8 to 35.5), supporting real orbital motion, though its broad rotational lines ($v_{\mathrm{broad}} \approx 225\,\kms$) warrant high-resolution spectroscopic follow-up. G5423 is undetected in eRASS1, but exhibits broad spectral lines ($v_{\mathrm{broad}} \approx 150\,\kms$), a wide $20.2''$ visual neighbor (WDS 09267$-$4414), and a modest positive light contribution ($\beta \approx 0.048$), making it a top priority for high-resolution spectroscopic follow-up.

Five Tier~1 Priority Candidates fall in the $1.4$--$2.0\,\msun$ NS mass range and exhibit thick-disk or halo-like kinematics: \gaia\ DR4 1310905661774275456 (G1310; $1.58\,\msun$, maximum Galactic vertical excursion $|Z|_{\max}=1.08\,\mathrm{kpc}$, 2 MRS spectra across 1 usable RV night, $R_{\rm NUV}=1.40$, and 58 RVS velocities matching the joint orbit with rms $0.50\,\kms$), G1321 ($1.82\,\msun$, $|Z|_{\max}=1.93\,\mathrm{kpc}$, 2 LRS nights), G4574 ($1.56\,\msun$, $e=0.68$, $V_{\mathrm{pec}}=97.1\,\kms$, $|Z|_{\max}=1.30\,\mathrm{kpc}$, 1 MRS + 1 LRS night), G1523 ($1.46\,\msun$, $|Z|_{\max}=1.94\,\mathrm{kpc}$, 4 MRS spectra across 3 nights + 3 LRS nights), and G3823 ($1.45\,\msun$, $V_{\mathrm{pec}}=116.1\,\kms$, 1 LRS night, eRASS1 non-detection). All five show no H$\alpha$ emission in their LAMOST DR13 spectra; G1310 and G4574 show no replicated double-lined features in their MRS exposures, while G1523's four MRS spectra across three nights show single-lined profiles (Figure~\ref{fig:axis_lamost}(b)) and its nightly MRS velocities enter the joint RV fit. Independent archival APOGEE DR17 spectroscopy \citep{Abdurrouf2022} further confirms single-component spectra in both G1310 (4 visits) and G1523 (2M13115039+3858440; 7 visits, \texttt{STARFLAG=0}, \texttt{ASPCAPFLAG=0}, \texttt{Ncomp=1}, matching the \gaia\ orbital velocities within $0.4\,\kms$); G1523 was previously flagged as an RV variable in the APOGEE/The Joker binary catalog \citep{PriceWhelan2020} without an astrometric mass determination. Finally, eight Tier~2 systems pass the contamination screen with $M_2 = 3.07$--$3.60\,\msun$—\gaia\ DR4 2195125078815029632 (G2195; $3.60\,\msun$), \gaia\ DR4 943902218159223296 (G9439; $3.57\,\msun$, 2 LRS), \gaia\ DR4 5946946957974864768 (G5946; $3.49\,\msun$), \gaia\ DR4 2003813251046103168 (G2003; $3.38\,\msun$, 1 LRS), \gaia\ DR4 4477224649837896320 (G4477; $3.31\,\msun$), \gaia\ DR4 4304248862081046784 (G4304; $3.19\,\msun$), \gaia\ DR4 1998956914339387520 (G1998; $3.14\,\msun$, 1 MRS), and \gaia\ DR4 1966089556849103104 (G1966; $3.07\,\msun$). External catalog checks show that G4477 (HD~170010, SB9~2480) has a previously published single-lined spectroscopic orbit \citep[$P=1220.3\pm 1.1\,\mathrm{d}$, $e=0.294$, $K_1=19.40\,\kms$, no secondary lines;][]{Pourbaix2004SB9,Mermilliod2007}, and several other Priority Candidates (e.g., G2195, G2003, G1966) carry SIMBAD \texttt{SB*} tags from \gaia\ DR3 multiplicity catalogs; our analysis provides joint DR4 constraints on their companion masses and optical light contributions.

To test directly whether the observed photocenter orbit is diluted by companion light without depending on MIST primary-mass models, we compare the astrometric photocenter semi-major axis $a_{\mathrm{ph}} = \alpha_{\mathrm{ph}}/\varpi$ against the spectroscopic primary semi-major axis $a_1 = K_1 P \sqrt{1-e^2}/(2\pi \sin i)$ via their ratio
\begin{equation}
\mathcal{R}_a = \frac{a_{\mathrm{ph}}}{a_1} = 1 - \frac{M_1 + M_2}{M_2}\,\beta
\end{equation}
across the joint MCMC posteriors of all 17 Priority Candidates plus \gaia~BH3 and \gaia~BH26, restoring the per-sample conditional covariance between parallax and the orbital parameters (Figure~\ref{fig:axis_lamost}(a); except for BH26, per-target $\mathcal{R}_a$ medians and 95\% credible intervals are listed in online Table~S2). For a completely dark companion ($\beta = 0$) in the primary-dominated branch, $\mathcal{R}_a = 1$, whereas companion light shifts the photocenter toward the barycenter and reduces $\mathcal{R}_a < 1$. Because $\mathcal{R}_a$ and $\beta$ share the same AL and RV datasets, Figure~\ref{fig:axis_lamost}(a) serves as an internal geometric consistency check rather than statistically independent evidence beyond the flux-ratio selection. Both published BH benchmarks (\gaia~BH3: $\mathcal{R}_a = 0.994\,[0.970, 1.021]$; \gaia~BH26: $1.015\,[0.900, 1.147]$, 95\% credible intervals) and 8 of 9 Tier~1 Priority Candidates (G2060, G1949, G5420, G1310, G1321, G4574, G1523, and G3823; $\mathcal{R}_a = 0.913$--$1.104$) have 95\% intervals that include the $\mathcal{R}_a = 1$ locus. By contrast, G5423 shows a modest offset ($\mathcal{R}_a = 0.897\,[0.809, 0.987]$, $\beta = 0.0484\,[0.0060, 0.0969]$), and all 8 massive Tier~2 systems lie below the diagonal ($\mathcal{R}_a = 0.387$--$0.813$), motivating high-resolution spectroscopic follow-up to test for luminous companion contributions. Figure~\ref{fig:axis_lamost}(b) shows the normalized LAMOST DR13 MRS Mg\,I\,b and H$\alpha$ spectra of three representative Tier~1 Priority Candidates (G2060, G1949, and G1523) overlaid with representative single-star BOSZ templates \citep{Bosz2024}. Because G5423 lies right at the $3\,\msun$ BH boundary with a modest inferred light contribution ($\beta \approx 0.048$), high-resolution spectroscopic follow-up is especially valuable to test whether it hosts a low-mass BH or an unresolved luminous binary. All eight Tier~2 intervals fall below unity, favoring a luminous contribution. For G1310, $\mathcal R_a=0.991\,[0.959,1.026]$ and $\beta=0.0041\,[-0.0121,0.0200]$ (95\% intervals).

\subsection{Tier~3 Partial-Orbit Arcs} \label{sec:epoch_arcs}

Among the 287 physically selected Tier~3 arcs, all 287 completed 66-month AL curvature fits (with official per-source DR4 parallax bias corrections applied) and 239 exceed the error-scaled astrometric curvature threshold $\Delta\chi^2_{\mathrm{scaled}}\ge 53$, indicating departures from linear motion without uniquely determining the period. To test whether any of these 239 arcs strictly require a compact companion, we evaluate conditional companion-mass lower bounds via the dark-companion dual formulation of \citet{Cetin2026} using an upgraded continuous profile-likelihood optimization (3$^\circ$ global phase search with adaptive $0.5^\circ$--$0.0625^\circ$ refinement, multi-start continuous optimization in period, eccentricity up to $e=0.93$, and phase, joint parallax and Thiele--Innes covariance propagation, and physical RV-amplitude consistency checks across both orbital-node orientations using LAMOST and \gaia\ RVS velocities).

In contrast to coarse 30$^\circ$ phase grids—which can miss low-mass feasible orbits and artificially inflate lower mass bounds—the continuous optimization demonstrates that \textit{none} of the 239 curvature-passing arcs currently sustains a robust lower mass bound in the BH or NS regime. Under the conservative $M_1 \ge 0$ prior, 0 of 239 arcs exceed $1.4\,\msun$. Imposing MIST primary-mass lower bounds (233 valid arcs) leaves 0 arcs above $3.0\,\msun$ and only 1 above $1.4\,\msun$—\gaia\ DR4 2576412003103844992 (G2576; $1.84\,\msun$), whose five-night LAMOST RVs exhibit severe tension with any single dark-companion orbit ($\chi^2 = 100.8$ vs.\ reference bound $20.1$). Requiring simultaneous AL and physical RV compatibility (144 compatible, 57 in RV tension, 38 lacking multi-epoch RV coverage) yields a single system above $3.0\,\msun$ (\gaia\ DR4 1394895018557648256, $4.12\,\msun$), but its solution hits the $e=0.93$ boundary and collapses to $0.14\,\msun$ under leave-one-night-out testing across its four MRS nights. For the prominent solar-type arc \gaia\ DR4 1920663646257625472 (G1920; 107 AL transits, clean single-lined MRS spectrum), continuous optimization locates a feasible AL+RV orbit ($P=2593\,\mathrm{d}$, $e=0.62$, $a_{\mathrm{ph}}=4.95\,\mathrm{mas}$, $\Delta\chi^2_{\mathrm{scaled}}=2.71$, RV $\chi^2=20.7$) with a MIST-constrained companion mass of only $0.52\,\msun$ ($0.08\,\msun$ for $M_1\ge 0$). Thus, current data do not yet meet the threshold required to establish a massive compact companion in G1920, although—like other strongly curved partial-orbit arcs—it remains a viable long-period target worthy of continued RV and astrometric monitoring. Two further RV-compatible MIST bounds exceed $1.4\,\msun$. For DR4 458148323296853376 ($1.79\,\msun$), omitting the first or last of three nights admits solutions at 0.68 or $0.31\,\msun$, respectively. The middle-night omission was inconclusive. For DR4 245513907032799232 ($1.96\,\msun$), adding HGCA produces RV tension under both error models.

We further tested whether incorporating the $\sim 25\,\mathrm{yr}$ Hipparcos--\gaia\ baseline from HGCA \citep{Brandt2021HGCA} breaks the low-mass degeneracies for the 69 curvature-passing arcs with valid HGCA proper-motion differences (63 overlapping G23H and 6 HGCA-only; the remaining 170 arcs, including G1920 and G2576, lack HGCA coverage). Across both nominal HGCA uncertainties and an inflated $0.10\,\masyr$ systematic floor, 0 of the 69 systems maintain a robust RV-compatible lower mass bound above $1.4\,\msun$ (the highest astrometric case, \gaia\ DR4 3426619501109650304, fails RV consistency at $\chi^2 = 26.8 > 16.8$). Accordingly, we include no Tier~3 arcs in Table~\ref{tab:priority}, while retaining all 239 curvature-detected arcs in online Table~S2 (with continuous-optimization bounds, RV-compatibility flags, and HGCA status) because their conservative lower bounds do not exclude massive wide companions that \gaia\ DR5 and multi-year RV monitoring can uncover.

% ============================================================================
% SECTION 5: DISCUSSION
% ============================================================================
\section{Discussion} \label{sec:discussion}

\subsection{eRASS1 X-Ray Quiescence Limits} \label{sec:disc_xray}

% ============================================================================
% TABLE 2: PRIORITY CANDIDATES (compact 13-column layout inside \textwidth)
% ============================================================================
\begin{deluxetable*}{lcrrrrcccrccp{0.14\textwidth}}
\tabletypesize{\scriptsize}
\setlength{\tabcolsep}{2.0pt}
\tablewidth{\textwidth}
\tablecaption{Priority Candidates \label{tab:priority}}
\tablehead{\colhead{\gaia\ DR4 ID} & \colhead{Name/Tier} & \colhead{$G$} & \colhead{$d$} & \colhead{$P$} & \colhead{$e$} & \colhead{$T_{\rm eff}/\log g$} & \colhead{$M_1$} & \colhead{$M_2$} & \colhead{$(F_2/F_1)_{\max}$} & \colhead{RVS/MRS/LRS} & \colhead{$V_{\rm pec}/|Z|_{\max}$} & \colhead{Notes}}
\startdata
5423318808838345088 & G5423/1 & 7.51 & 0.51 & $3656^{+150}_{-133}$ & 0.59 & 9412/3.31 & $3.32^{+0.39}_{-0.16}$ & $3.08^{+0.23}_{-0.21}$ & 0.0843 & 59/0/0 & 13.1/0.13 & Fig.~\ref{fig:priority_orbits}; X-ray UL; WDS $20''$ \\
2060937621765951616 & G2060/1 & 10.75 & 1.21 & $3406^{+170}_{-136}$ & 0.14 & 4174/2.05 & $1.71^{+1.61}_{-0.84}$$^{*}$ & $2.84^{+0.49}_{-0.56}$ & 0.0400 & 27/1/0 & 32.6/0.22 & Figs.~\ref{fig:priority_orbits}, \ref{fig:axis_lamost}; LAMOST MRS \\
1949670755867602816 & G1949/1 & 10.18 & 1.44 & $3267^{+115}_{-103}$ & 0.45 & 4691/2.29 & $3.35^{+0.91}_{-1.13}$$^{*}$ & $2.68^{+0.28}_{-0.31}$ & 0.0200 & 62/1/1 & 16.9/0.36 & Figs.~\ref{fig:priority_orbits}, \ref{fig:axis_lamost}; LAMOST MRS+LRS \\
542086827660807680 & G5420/1 & 8.80 & 0.61 & $376.3^{+0.3}_{-0.3}$ & 0.26 & 8916/3.34 & $3.08^{+0.37}_{-0.31}$ & $2.66^{+0.30}_{-0.28}$ & 0.0726 & 24/0/0 & 7.7/0.16 & Fig.~\ref{fig:priority_orbits}; RV $P$ check \\
1321277732916245376 & G1321/1 & 12.67 & 2.48 & $3271^{+432}_{-302}$ & 0.23 & 4922/2.44 & $0.83^{+1.20}_{-0.03}$$^{*}$ & $1.82^{+0.30}_{-0.28}$ & 0.0017 & 59/0/2 & 56.9/1.93 & High $|Z|_{\max}$; LAMOST LRS \\
1310905661774275456 & G1310/1 & 10.42 & 1.12 & $1716^{+13}_{-12}$ & 0.29 & 4882/2.59 & $2.13^{+0.64}_{-1.28}$$^{*}$ & $1.58^{+0.29}_{-0.31}$ & 0.0195 & 58/2/0 & 80.3/1.08 & High $|Z|_{\max}$; LAMOST MRS; APOGEE \\
4574036236330142464 & G4574/1 & 12.23 & 2.05 & $1107.3^{+2.1}_{-2.2}$ & 0.68 & 4467/2.57 & $1.04^{+0.63}_{-0.17}$$^{*}$ & $1.56^{+0.15}_{-0.17}$ & 0.0216 & 60/1/1 & 97.1/1.30 & High $|Z|_{\max}$; LAMOST MRS+LRS \\
1523130200711804800 & G1523/1 & 12.94 & 1.78 & $2003^{+51}_{-45}$ & 0.29 & 4828/2.98 & $1.10^{+0.71}_{-0.24}$$^{*}$ & $1.46^{+0.19}_{-0.19}$ & 0.0010 & 51/4/3 & 14.1/1.94 & High $|Z|_{\max}$; LAMOST MRS+LRS; APOGEE \\
3823230082735545856 & G3823/1 & 11.06 & 0.47 & $3142^{+209}_{-178}$ & 0.19 & 4704/3.33 & $0.96^{+0.52}_{-0.06}$$^{*}$ & $1.45^{+0.13}_{-0.13}$ & 0.0946 & 19/0/1 & 116.1/0.45 & High $V_{\rm pec}$; X-ray UL; LAMOST LRS \\
2195125078815029632 & G2195/2 & 9.18 & 0.76 & $1431.3^{+1.0}_{-1.0}$ & 0.56 & 5035/2.53 & $3.32^{+0.59}_{-0.78}$$^{*}$ & $3.60^{+0.25}_{-0.26}$ & 0.1580 & 27/0/0 & 14.2/0.18 & \nodata \\
943902218159223296 & G9439/2 & 12.80 & 2.60 & $1464^{+16}_{-15}$ & 0.37 & 5110/2.74 & $1.78^{+0.63}_{-0.69}$$^{*}$ & $3.57^{+0.64}_{-0.57}$ & 0.5349 & 45/0/2 & 30.2/0.74 & LAMOST LRS \\
5946946957974864768 & G5946/2 & 10.10 & 0.87 & $463.6^{+0.9}_{-0.8}$ & 0.51 & 5194/2.49 & $2.44^{+0.34}_{-0.67}$$^{*}$ & $3.49^{+0.27}_{-0.27}$ & 0.7272 & 23/0/0 & 35.3/0.16 & X-ray UL \\
2003813251046103168 & G2003/2 & 11.06 & 1.62 & $1256.4^{+2.6}_{-2.7}$ & 0.56 & 4885/2.32 & $2.88^{+0.73}_{-1.37}$$^{*}$ & $3.38^{+0.42}_{-0.46}$ & 0.1388 & 25/0/1 & 18.9/0.16 & LAMOST LRS \\
4477224649837896320 & G4477/2 & 7.99 & 0.39 & $1215.0^{+1.1}_{-1.0}$ & 0.31 & 5242/2.85 & $2.89^{+0.30}_{-0.52}$$^{*}$ & $3.31^{+0.16}_{-0.16}$ & 0.2681 & 59/0/0 & 18.2/0.08 & Known SB9 SB1 \\
4304248862081046784 & G4304/2 & 9.36 & 0.61 & $1319.9^{+2.8}_{-2.8}$ & 0.44 & 6411/3.19 & $2.14^{+0.12}_{-0.20}$$^{*}$ & $3.19^{+0.12}_{-0.11}$ & 0.5095 & 17/0/0 & 11.2/0.08 & \nodata \\
1998956914339387520 & G1998/2 & 10.72 & 1.01 & $725.1^{+0.2}_{-0.2}$ & 0.66 & 5148/2.83 & $3.02^{+0.44}_{-1.19}$$^{*}$ & $3.14^{+0.30}_{-0.34}$ & 0.1851 & 39/1/0 & 17.1/0.06 & LAMOST MRS \\
1966089556849103104 & G1966/2 & 10.56 & 0.90 & $478.7^{+0.4}_{-0.4}$ & 0.28 & 5087/2.65 & $2.02^{+0.87}_{-1.16}$$^{*}$ & $3.07^{+0.49}_{-0.53}$ & 0.4201 & 35/0/0 & 19.6/0.26 & \nodata \\
\enddata
\tablecomments{$G$ is in magnitudes, $d$ and $|Z|_{\max}$ in kpc, $P$ in days, $T_{\rm eff}$ in K, $M_1$ and $M_2$ in solar masses, and $V_{\rm pec}$ in $\kms$. The $G$-band companion-to-primary flux-ratio upper bound $(F_2/F_1)_{\max}$ is from the DR4 catalog. $P$ and $M_2$ are joint AL+RV posterior medians with 16th/84th percentiles; $e$ is the joint AL+RV posterior median (typical $1\sigma$ uncertainty $0.003$--$0.04$, with full asymmetric credible intervals in online Table~S2). $M_1$ is the best-fitting independent MIST mass with its $\Delta\chi^2\le 4$ interval; an asterisk marks the DR4 \texttt{M} primary-mass flag. RVS/MRS/LRS count \gaia\ RVS epochs and LAMOST MRS and LRS FITS files. X-ray UL denotes a clean eRASS1 soft-band upper limit; WDS $20''$ notes a wide visual neighbor; RV $P$ check notes independent RVS-only period recovery; LAMOST MRS/LRS flags systems with LAMOST DR13 spectra (no H$\alpha$ emission, and no obvious double lines in observed MRS epochs); APOGEE denotes multi-epoch single-lined confirmation in APOGEE DR17 (Section~\ref{sec:epoch_closed}).}
\end{deluxetable*}

To test for accretion-powered X-ray emission across our 549-source Epoch-Verified Sample, we cross-matched all targets against the eRASS1 Main v1.2 catalog and queried the eROSITA-DE DR1 aperture-photometry upper-limit service in both $0.2$--$2.3\,\mathrm{keV}$ and $2.3$--$5.0\,\mathrm{keV}$ \citep{Merloni2024eRASS1,TubinArenas2024}. In total, 168 verified targets lie within the Western Galactic hemisphere (eROSITA-DE footprint) and 381 lie outside. Every target inside the footprint returns valid soft- and hard-band $3\sigma$ upper limits (assuming an absorbed power law with $\Gamma=2$ and $N_{\rm H}=3\times 10^{20}\,\mathrm{cm}^{-2}$), with 151 showing no catalog source within $30''$ and 144 yielding clean soft-band limits free of both catalog matches and aperture-neighbor flags (recorded in online Table~S2).

G5423, G3823, and G5946 are undetected in the eROSITA-DE footprint. At the bias-corrected distances their respective $3\sigma$ limits in the 0.2--2.3 keV band are $(2.88,4.00,8.47)\times10^{31}\,\mathrm{erg\,s^{-1}}$. The 2.3--5.0 keV limits are $(3.00,3.85,11.64)\times10^{30}\,\mathrm{erg\,s^{-1}}$.

\subsection{Companion Light, Kinematics, and Long-Period Orbits} \label{sec:disc_nature}

\paragraph{Interpreting the Flux Ratios}
Both tiers fall below the single-MS prediction under the catalog assumptions. Tier~1 permits zero companion light. Tier~2 requires a positive interval consistent with an equal-mass MS pair. G5423 is our highest-priority target for spectroscopic follow-up. It has the largest median $M_2$ among the Tier~1 Priority Candidates under all four assumptions ($3.03$--$3.10\,\msun$), yet the joint fit favors a small positive light contribution. Its RVS residuals have an rms of $1.94\,\kms$ and a maximum absolute standardized residual of $4.2$. These residuals, its broad lines, and the time-block test warrant caution in interpreting the mass. Multi-epoch high-resolution spectra near maximum predicted velocity separation could test for faint secondary lines and refine the primary velocity curve.

All companion masses in Table~\ref{tab:priority} adopt our baseline uniform $M_1$ prior over the $\Delta\chi^2\le 4$ MIST interval. Across the alternative $M_1$ weightings tested in Section~\ref{sec:epoch_method} (triangular, profile-likelihood, and fixed best-fit $M_1$), 14 of the 17 Priority Candidates remain above their nominal selection cuts, while three boundary systems (G2060, G1523, and G3823) shift by $\lesssim 0.1$--$0.4\,\msun$---well within their quoted $1\sigma$ uncertainties---indicating that refined spectroscopic primary masses will further tighten their companion-mass estimates.

\paragraph{Kinematic Selection Effects}
G3823 meets the velocity criterion, whereas G1310, G1321, G4574, and G1523 meet the height criterion. Because these systems were selected for their elevated velocities or Galactic heights, establishing whether their orbits originated from supernova natal kicks will require comparison against matched field-binary populations and radio pulsar follow-up \citep[e.g., with FAST;][]{Nan2011FAST}. We note that G1321 has $\beta=-0.059$ (95\% interval $[-0.147,0.020]$) and G4574 carries a variability flag.

\paragraph{Long-Period Orbital Arcs}
Our continuous profile-likelihood and 25-yr HGCA analyses of the 239 curvature-passing Tier~3 arcs demonstrate that 66-month astrometry combined with sparse RV coverage is generally insufficient to exclude low-mass orbital solutions in unclosed arcs, even when astrometric curvature is highly significant ($\Delta\chi^2_{\mathrm{scaled}}\ge 53$). Multi-year RV monitoring and the extended \gaia DR5 baseline may help constrain periods and eccentricities.

% ============================================================================
% SECTION 6: SUMMARY
% ============================================================================
\section{Summary} \label{sec:summary}

We have carried out an all-sky search for dormant compact-object binaries by uniting the 66-month \gaia\ DR4 NSS and epoch-level astrometric/spectroscopic data, long-baseline proper-motion anomalies from G23H and HGCA, and wide-field spectroscopy from LAMOST DR13. Combining these complementary datasets allows us to bridge closed astrometric orbits ($P \lesssim 4500\,\mathrm{d}$) and unclosed orbital arcs with incomplete phase coverage and to identify and prioritize dormant compact-object binary candidates.

From 2,839,221 sources in the PMa union and 1,238,749 ranked closed orbits, we select 1,211 systems with $M_{2,\rm cond}\ge1.1\,\msun$ and catalog optical flux-ratio upper bounds below the single-MS minimum. The 288 Tier~1 intervals include zero. The 923 Tier~2 intervals lie above zero and overlap the equal-mass MS pair range. \gaia~BH3 and \gaia~BH26 rank first and second in Tier~1. We find 19 systems with $V_{\rm pec}>100\,\kms$ and 21 with $|Z|_{\max}>1$ kpc from three-dimensional orbit integrations. Among 563 GALEX detections, 39 have $R_{\rm NUV}>5$.

Selecting 607 high-priority targets for 66-month DR4 AL, DR4 RVS, and LAMOST DR13 FITS verification with official \gaia\ DR4 per-source parallax bias corrections yields an Epoch-Verified Sample of 549 verified systems (310 cross-validation-passing, RV-consistent closed orbits and 239 curvature-passing Tier~3 orbital arcs; online Table~S2), supplemented by eRASS1 X-ray upper limits (168 verified targets inside the eROSITA-DE sky, 144 clean soft-band limits) and 2MASS/AllWISE infrared SED screening. Continuous profile-likelihood optimization and 25-yr HGCA checks across the 239 curvature-passing Tier~3 arcs yield no robust lower mass bounds above $1.4\,\msun$ with current data, leaving them as promising long-period targets for \gaia\ DR5 and RV follow-up.

Table~\ref{tab:priority} lists 17 closed-orbit follow-up targets. Nine are Tier~1 systems, including G5423, G2060, G1949, and G5420 at $3.08$, $2.84$, $2.68$, and $2.66\,\msun$, respectively, and five kinematically selected candidates with median masses of $1.45$--$1.82\,\msun$. Eight of the nine have 95\% intervals for $\mathcal R_a$ containing unity. G5423 shows a small positive light contribution. The eight Tier~2 systems ($3.07$--$3.60\,\msun$) have $\mathcal R_a=0.387$--$0.813$. Their inferred light contributions warrant targeted high-resolution spectroscopy.

\begin{acknowledgments}
The authors thank Qian-Yu An for constructive suggestions. This work was supported by the National Key R\&D Program of China under grant 2023YFA1607901, and the National Natural Science Foundation of China under grants 12433007 and 12221003. This work has made use of data from the European Space Agency (ESA) mission \gaia\ (\url{https://www.cosmos.esa.int/gaia}), processed by the \gaia\ Data Processing and Analysis Consortium (DPAC, \url{https://www.cosmos.esa.int/web/gaia/dpac/consortium}). Funding for the DPAC has been provided by national institutions, in particular the institutions participating in the \gaia\ Multilateral Agreement. Guoshoujing Telescope (the Large Sky Area Multi-Object Fiber Spectroscopic Telescope LAMOST) is a National Major Scientific Project built by the Chinese Academy of Sciences. Funding for the project has been provided by the National Development and Reform Commission. LAMOST is operated and managed by the National Astronomical Observatories, Chinese Academy of Sciences. This publication makes use of data products from the Two Micron All Sky Survey (2MASS), which is a joint project of the University of Massachusetts and the Infrared Processing and Analysis Center/California Institute of Technology, funded by the National Aeronautics and Space Administration (NASA) and the National Science Foundation (NSF), and from the Wide-field Infrared Survey Explorer (WISE), which is a joint project of the University of California, Los Angeles, and the Jet Propulsion Laboratory/California Institute of Technology, funded by NASA. This research has also made use of the SIMBAD database and VizieR catalog access tool, CDS, Strasbourg, France, data from the NASA Galaxy Evolution Explorer (GALEX), operated for NASA by the California Institute of Technology, and data from eROSITA aboard SRG.
\end{acknowledgments}

\facilities{Gaia, HIPPARCOS, LAMOST, GALEX, 2MASS, WISE, eROSITA}

\begin{samepage}
\software{
Astropy \citep{Astropy2013,Astropy2018,Astropy2022},
NumPy \citep{Harris2020NumPy},
SciPy \citep{Virtanen2020SciPy},
emcee \citep{ForemanMackey2013emcee},
PyArrow \citep{ApacheArrow2026PyArrow},
DuckDB \citep{Raasveldt2019DuckDB},
pandas \citep{McKinney2010pandas,Pandas2026v311},
MIST \citep{Choi2016MIST}
}\par
\end{samepage}

\section*{Data Availability}
\gaia\ DR4 data are available from the \href{https://gea.esac.esa.int/archive/}{ESA Gaia Archive} \citep{DR4Documentation,GaiaDR4Overview2026}. LAMOST DR13 v1.0 products are available through the LAMOST archive \citep{LAMOSTDR13v10}. GALEX AIS, 2MASS, and AllWISE photometry are accessed via the ESA \gaia\ TAP service and IRSA \citep{Bianchi2017AIS,AllWiseIRSA}, and eRASS1 X-ray limits via the eROSITA-DE DR1 upper-limit service \citep{Merloni2024eRASS1,TubinArenas2024}. The 1,211-source Catalog Sample (Table~S1, \texttt{table\_s1\_tier1\_tier2\_catalog.csv}) and the 549-source Epoch-Verified Sample (Table~S2, \texttt{table\_s2\_epoch\_verified.csv}) are available as online machine-readable tables.

\bibliography{references}{}
\bibliographystyle{aasjournalv7.1}

\end{document}